\documentclass[sigconf]{acmart}
\usepackage{booktabs,multirow,xcolor,xspace}
\usepackage{tikz}
\usetikzlibrary{arrows.meta,positioning}

\setcopyright{none}
\renewcommand\footnotetextcopyrightpermission[1]{}
\acmConference[WSDM '27]{Proceedings of the 20th ACM International Conference on Web Search and Data Mining}{February 15--19, 2027}{Cordis, Hong Kong}
\acmYear{2027}
\acmDOI{}
\acmISBN{}

\newif\ifdraft\drafttrue

\newcommand{\sys}{RM\textsuperscript{3}CHM\xspace}

\begin{document}

\title{Causal Hypergraph Memory for Self-Evolving Multimodal Multilingual Agentic RAG}
\author{Tendai Mukande}
\affiliation{%
\institution{Rinn Artificial Intelligence\\Dublin City University}
  %\streetaddress{Glasnevin, Dublin 9}
  \city{Dublin}
  \country{Ireland}}
\email{tendai.mukande@dcu.ie}

\author{Blessed Ziyambe}
\affiliation{%
\institution{\mbox{Centre for Cyber-Physical Food, Energy and Water Systems}\\ University of Johannesburg}
  \city{Johannesburg}
  \country{South Africa}}
\email{bziyambe@ieee.org}

\author{Ruvimbo Maud Munetsi}
\affiliation{%
  \institution{
  Department of ICT Services\\Harare Institute of Technology\\}
  \city{}
  \country{Harare, Zimbabwe}}
\email{rmunetsi@hit.ac.zw}

\author{Noel O'Connor}
\affiliation{%
\institution{Rinn Artificial Intelligence\\Dublin City University}
%\streetaddress{Glasnevin, Dublin 9}
  \city{Dublin}
  \country{Ireland}}
\email{Noel.OConnor@dcu.ie}

\begin{abstract}

Multimodal multilingual Retrieval-Augmented Generation (MMRAG) seeks to retrieve relevant information across diverse modalities and languages. Most existing approaches rely on pairwise similarity and static memories, limiting their ability to capture higher-order relationships and adapt to evolving knowledge, especially for low-resource languages. To address these issues, we propose \textbf{RM$^3$CHM}, a causal hypergraph memory framework for self-evolving multimodal MMRAG. RM$^3$CHM aims to capture higher-order relationships across entities, modalities, and languages. Experimental evaluation shows that RM$^3$CHM improves retrieval and generation performance compared to state-of-the-art baselines. These results highlight the potential of causal hypergraph memory self-evolving multimodal multilingual agentic RAG.
\end{abstract}

\begin{CCSXML}
<ccs2012>
   <concept>
       <concept_id>10002951.10003317.10003371</concept_id>
       <concept_desc>Information systems~Specialised information retrieval</concept_desc>
       <concept_significance>500</concept_significance>
       </concept>
   <concept>
       <concept_id>10002951.10003317.10003338</concept_id>
       <concept_desc>Information systems~Retrieval models and ranking</concept_desc>
       <concept_significance>500</concept_significance>
       </concept>
   <concept>
       <concept_id>10002951.10003317.10003347</concept_id>
       <concept_desc>Information systems~Retrieval tasks and goals</concept_desc>
       <concept_significance>500</concept_significance>
       </concept>
 </ccs2012>
\end{CCSXML}

\ccsdesc[500]{Information systems~Specialised information retrieval}
\ccsdesc[500]{Information systems~Retrieval models and ranking}
\ccsdesc[500]{Information systems~Retrieval tasks and goals}
\keywords{multimodal multilingual retrieval,  agentic RAG, hypergraph memory, low-resource languages}

\maketitle

%====================================================================
\section{Introduction}

Multimodal and multilingual models increasingly need to reason over heterogeneous data distributed across languages, modalities, sources, and temporal contexts. Retrieval-augmented generation (RAG)~\cite{lewis2020retrieval} has emerged as an effective paradigm for grounding generated responses in external knowledge. However, most existing RAG approaches treat retrieval primarily as a one-shot semantic matching problem, in which documents or multimodal instances relevant to a query are retrieved from an index and passed to a generation model \cite{wang2025causalrag}. Consequently, a model may fail to establish relationships, resolve inconsistencies, and connect observations to events and their outcomes \cite{edge2024graphrag}.

Recent approaches have explored adaptive retrieval~\cite{jiang2023flare,asai2024selfrag,yan2024crag}, graph-based retrieval~\cite{gutierrez2024hipporag}, and multimodal RAG~\cite{chen2022murag} to improve model reasoning. These developments demonstrate that retrieval can extend beyond static query–document matching. However, a fundamental challenge remains: \textit{given the evidence already acquired, how can a model identify what information is still missing to support the reasoning task?} Most existing approaches mainly focus on selecting relevant evidence, refining retrieval results, or exploiting relational structures among available information and less attention has been given to identifying insufficiently supported relationships and dependencies, and using these gaps to guide subsequent retrieval \cite{joren2025sufficient, trivedi2023ircot}. Consequently, a system may accumulate multiple relevant pieces of evidence without determining whether they collectively provide sufficient support for the required reasoning process \cite{jiang2023flare}.
This challenge is more pronounced in \textit{multilingual and low-resource settings}, where limited training data, sparse information resources, and uneven representation in multilingual models can reduce retrieval accuracy, resulting in the generation of inaccurate responses ~\cite{thapliyal2022xm3600, anugraha2025m4rag}. Consider a flood event in a rural community where flood reports are published in a low-resource language such as Shona \cite{mukande2026morphology}, satellite images capture the extent of inundation, and subsequent reports in English document infrastructure damage and emergency response. A query asking which communities were affected and how the flooding disrupted essential services requires connecting this evidence across sources, languages and modalities.  A report may identify an affected settlement, and an image provides evidence of inundation and a later report documents the resulting disruption to road access. Retrieving these sources independently does not necessarily establish the relationships needed to reconstruct the event or support a complete answer. Effective multimodal multilingual RAG therefore requires not only a memory mechanism capable of integrating and preserving heterogeneous evidence, but also an evidence-driven retrieval strategy that identifies missing information and acquires additional evidence to resolve incomplete relationships and dependencies \cite{carlsson2022mclip}.

To address these challenges, we propose \textbf{Recursive Multimodal Multilingual Causal Hypergraph Memory (RM$^3$CHM)}, a self-evolving MMRAG framework. Rather than treating retrieval as a one-shot query–document matching process, RM$^3$CHM aims to capture higher-order semantic dependencies for heterogeneous multimodal information and preserve the context in which observations arise. A hypergraph-based memory model is applied to retrieve information as new evidence becomes available.
Relationships with insufficient support are identified as \textit{causal gaps} and converted into targeted retrieval objectives \cite{wang2025causalrag}. The retrieval agent then selects additional actions according to their expected reduction in uncertainty relative to retrieval cost. Newly acquired evidence is incorporated into the hypergraph, allowing existing relationships to be refined, new dependencies to be established, and unresolved gaps to be reassessed.

Our main contributions are threefold. First, we introduce a \textbf{multimodal multilingual causal hypergraph memory} that captures heterogeneous observations, provenance, and higher-order dependencies across languages and modalities. Second, we develop a \textbf{causal gap discovery mechanism} that identifies insufficiently supported relationships and translates them into explicit retrieval objectives. Third, we propose \textbf{uncertainty-driven recursive retrieval}, enabling agents to acquire additional evidence, reduce unresolved uncertainty, and iteratively evolve the memory. We evaluate RM$^3$CHM across multimodal multilingual retrieval settings, including low-resource languages, in terms of retrieval effectiveness, evidence sufficiency, cross-lingual robustness, and memory evolution.
%====================================================================
\section{Related Work}
\paragraph{Adaptive RAG}
Following the retrieve-then-generate paradigm~\cite{lewis2020retrieval,karpukhin2020dpr}, recent research has introduced adaptive retrieval and iterative evidence refinement. FLARE triggers retrieval when generation confidence is low~\cite{jiang2023flare}, Self-RAG learns to retrieve and critique evidence using reflection tokens~\cite{asai2024selfrag}, CRAG evaluates retrieved documents and initiates corrective retrieval when their quality is insufficient~\cite{yan2024crag}, while IRCoT interleaves retrieval with chain-of-thought reasoning~\cite{trivedi2023ircot}. Although these methods improve retrieval adaptivity, we argue that their retrieval decisions are primarily driven by generation confidence, document quality, or intermediate reasoning steps rather than identification of missing evidence dependencies. 
Joren et al.~\cite{joren2025sufficient} introduce the notion of \emph{sufficient context} to assess evidence sufficiency, primarily to guide evidence acquisition. In contrast, \sys uses insufficiently supported relationships as  signals for recursive retrieval.

\paragraph{Structured and causal RAG}
GraphRAG constructs entity graphs and generates community summaries~\cite{edge2024graphrag}. HippoRAG combines knowledge graphs with personalised PageRank for associative retrieval~\cite{gutierrez2024hipporag}, and RAPTOR organises retrieved information into hierarchies of clustered summaries~\cite{sarthi2024raptor}. HyperGraphRAG represents higher-order textual relationships using hyperedges~\cite{luo2025hypergraphrag}, while CausalRAG exploits causal graphs for evidence retrieval~\cite{wang2025causalrag}. \sys extends this direction by updating its hypergraph memory within each reasoning episode and using weakly supported hyperedges to identify evidence gaps and guide subsequent retrieval. Unlike conventional hypergraph neural network-based methods~\cite{feng2019hgnn,bai2021hypergraph}, our approach uses adaptive reliability estimates to improve retrieval accuracy.

\paragraph{Multimodal and multilingual retrieval.}
Vision-language models such as CLIP \cite{radford2021clip}, ALIGN \cite{jia2021align}, and SigLIP \cite{zhai2023siglip}, alongside the ImageBind framework \cite{girdhar2023imagebind}, learn shared multimodal representations. Similarly, M-CLIP \cite{carlsson2022mclip}, MURAL \cite{jain2021mural}, and LaBSE ~\cite{feng2022labse} support cross-lingual representation alignment and retrieval. MuRAG extends retrieval-augmented generation to jointly retrieve textual and visual evidence~\cite{chen2022murag}.  IGLUE~\cite{bugliarello2022iglue} and M4-RAG ~\cite{anugraha2025m4rag} highlight multilingual multimodal retrieval challenges, such as limited evidence integration and ineffective retrieval. Notably, M4-RAG reports that retrieval can sometimes degrade the performance of larger vision-language models. \sys addresses this limitation by integrating heterogeneous evidence into an evolving causal hypergraph and recursively retrieving information to resolve insufficiently supported dependencies.

%====================================================================
\section{Methodology}
\label{sec:method}

\begin{figure}[t]
\centering
\resizebox{\columnwidth}{!}{%
\begin{tikzpicture}[
  box/.style={draw,rounded corners=2pt,align=center,font=\scriptsize,inner sep=2.5pt,minimum width=2.3cm,minimum height=0.62cm},
  arr/.style={-{Stealth[length=4pt]},thick}]
\node[box] (q) {Query $q$ +\\initial retrieval};
\node[box,right=0.55cm of q,xshift=0.1cm] (gen) {Generate +\\verify answer};
\node[box,fill=blue!8,below=0.55cm of q] (mem) {Hypergraph memory\\$\mathcal H^{(k)}$};
\node[box,right=0.55cm of mem,xshift=0.1cm] (gap) {Gap discovery\\$c_e<\tau_c$};
\node[box,right=0.55cm of gap,xshift=0.1cm] (act) {Action selection\\$\arg\max_a Q_\phi$};
\node[box,below=0.55cm of act] (ret) {Targeted\\retrieval $\Delta\mathcal E$};
\node[box,left=0.55cm of ret,xshift=-0.1cm] (upd) {Verify + update\\$\mathcal U$};
\draw[arr] (q) -- (mem);
\draw[arr] (mem) -- (gap);
\draw[arr] (gap) -- (act);
\draw[arr] (act) -- (ret);
\draw[arr] (ret) -- (upd);
\draw[arr] (upd) -| (mem.south) ;
\draw[arr] (gap) -- node[right,font=\tiny]{none} (gen);
\end{tikzpicture}}
\caption{Overview of an RM$^3$CHM episode. Initial retrieval
constructs a causal hypergraph memory. At each iteration,
causal gap discovery identifies insufficiently supported
dependencies, and uncertainty-driven action selection
determines the next targeted retrieval. Retrieved evidence
is verified and incorporated into the evolving memory.
The process terminates when evidence gaps are resolved, or the iteration budget is exhausted.}
\Description{Flow diagram of the recursive loop from hypergraph memory to gap discovery, action selection, targeted retrieval, verification and update, with an exit to answer generation.}
\label{fig:overview}
\end{figure}
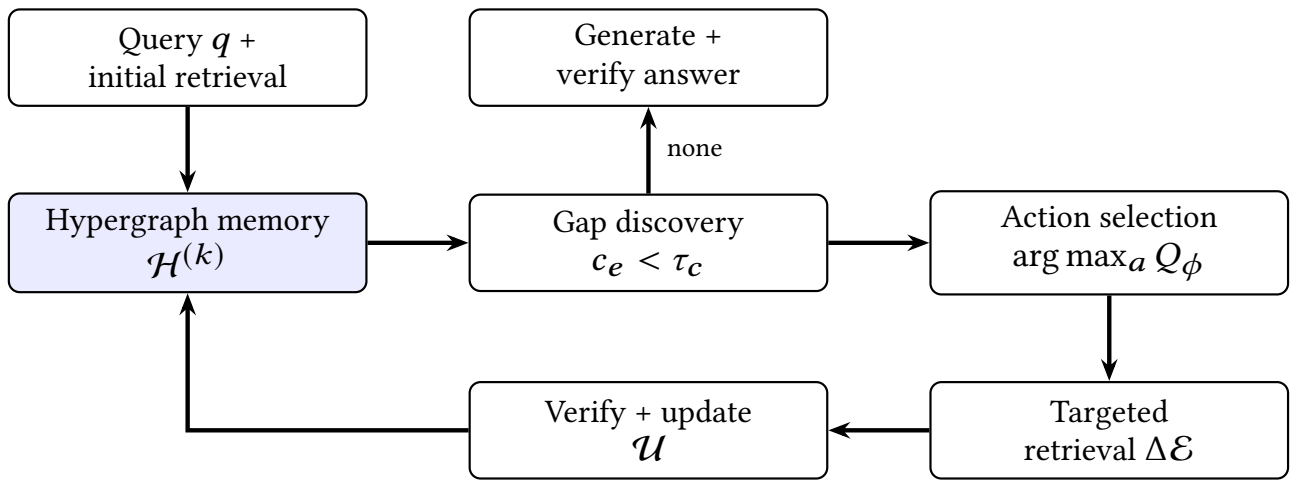

RM$^3$CHM is based on \textit{causal gap discovery}, which identifies insufficiently supported relationships in the accumulated evidence. Relationship confidence considers semantic support, cross-modal consistency, cross-lingual agreement, temporal coherence, and contradictory evidence. 
Given a query $q$ and a multimodal multilingual corpus, an \emph{episode} initialises memory $\mathcal H^{(0)}$ through dense retrieval and iteratively updates it for at most $B$ iterations (Fig.~\ref{fig:overview}). %Memory evolves within each episode but is not persisted across queries.
At iteration $k$, the memory is represented as
\begin{equation}
\mathcal H^{(k)}=
\left(V^{(k)},E^{(k)},c^{(k)}\right),
\label{eq:hypergraph_memory}
\end{equation}
where $V^{(k)}$ is the set of entities, $E^{(k)}$ is the set of
hyperedges, and $c^{(k)}$ assigns a confidence score to each
hyperedge. Each entity $v\in V^{(k)}$ represents an observation
(text, image, video, audio, or speech) with an embedding $z_v$
obtained from a frozen modality-specific encoder and metadata
$(m_v,\ell_v,t_v,p_v)$, representing its modality, language, and 
timestamp respectively. Each hyperedge $e\in E^{(k)}$ connects a subset of entities,
$e\subseteq V^{(k)}$, with $|e|\geq 2$ and represents a semantic relationship. Its confidence
$c_e\in[0,1]$ estimates the degree to which the available evidence
supports that relationship.

 A hyperedge may therefore connect multiple observations jointly, such as a rainfall report, an image and a local-language report, rather than representing only a pairwise association. Each hyperedge also maintains an evidence requirement specification, denoted by $\rho_e$, describing the additional evidence needed to establish or verify the relationship. This specification allows a relationship to remain unresolved without introducing entities that have not yet been retrieved.

\subsection{Gap discovery}

\paragraph{Proposing candidate hyperedges.}
At each iteration, the agent receives the query $q$ and a compact
listing of the entity
descriptions. These descriptions comprise the available text, audio transcripts or images. The agent
proposes evidence
requirements $\rho_e$ describing information not yet present in
memory. The proposed candidates form a set
$\mathcal C^{(k)}$. Candidates referencing unknown entity identifiers
or containing fewer than two existing members are discarded.
Missing evidence is represented through $\rho_e$, instead of through
references to non-existent entities. At most $N_{\max}=8$ valid
candidates are retained per iteration, in the order proposed by
the agent. The retained candidates are incorporated into the
hypergraph and scored alongside existing relationships.

\paragraph{Scoring.}
For each candidate or existing hyperedge $e$, we construct a
five-dimensional feature vector and estimate its confidence:
\begin{equation}
\mathbf{x}_e=
[S_e,M_e,L_e,T_e,1-C_e],
\qquad
c_e=\sigma\left(f_\theta(\mathbf{x}_e)\right),
\label{eq:gap_scoring}
\end{equation}
where $\sigma(\cdot)$ is the sigmoid function and
$f_\theta$ is a multilayer perceptron (MLP) with trainable
parameters $\theta$. The features are defined as follows:
$S_e$ measures semantic support through mean pairwise cosine
similarity in a shared projected embedding space;
$M_e$ measures cross-modal consistency, incorporating VLM-generated
descriptions for visual evidence;
$L_e$ measures cross-lingual agreement using LaBSE embeddings
~\cite{feng2022labse};
$T_e$ measures temporal compatibility based on timestamp proximity
and the consistency of the proposed temporal ordering; and
$C_e$ estimates the maximum pairwise contradiction 
using Large Language Model (LLM)-generated answer-token probabilities. The transformation
$1-C_e$ makes the contradiction feature consistent with the
direction of the other support features: higher values indicate
stronger consistency. All features are normalised to $[0,1]$;
inapplicable features are assigned the neutral value $0.5$. The confidence scorer is trained using the gap-classification
objective $\mathcal L_{\text{gap}}$. The evidence-gap set is
defined as
\begin{equation}
\mathcal G^{(k)}
=
\{e\in E^{(k)}:c_e<\tau_c\},
\label{eq:gap_set}
\end{equation}
Thus, a gap is a candidate relationship whose available evidence
does not yet meet the confidence threshold. Its associated
requirement $\rho_e$ specifies the additional evidence sought by
the retrieval policy. Gap discovery consequently identifies
incomplete evidence requirements rather than simply missing
documents.

\paragraph{Gap-directed retrieval and generation}

For each identified gap $g\in\mathcal G^{(k)}$, the retrieval
policy considers five action types:
\begin{equation}
\mathcal A_g=
\{a_{\text{source}},a_{\text{modality}},
a_{\text{language}},a_{\text{traverse}},a_{\text{query}}\},
\label{eq:retrieval_actions}
\end{equation}
where $a_{\text{source}}$ selects an alternative evidence source;
$a_{\text{modality}}$ seeks evidence in another modality;
$a_{\text{language}}$ targets another language;
$a_{\text{traverse}}$ explores connected entities and relationships
in the hypergraph; and $a_{\text{query}}$ issues a targeted retrieval
query derived from the evidence requirement $\rho_g$. The retrieval state is denoted by
$s_k=(q,\mathcal H^{(k)},k,b_k)$, where $q$ is the input query,
$\mathcal H^{(k)}$ is the current memory, $k$ is the iteration
index and $b_k=B-k$ is the remaining retrieval budget. For each
available action $a$, the policy estimates the expected improvement
in evidence resolution,
$\widehat{\Delta\mathcal U}(a\mid g,s_k)$, relative to its
estimated execution cost:
\begin{equation}
Q_\phi(a\mid g,s_k)=
\frac{\widehat{\Delta\mathcal U}(a\mid g,s_k)}
{\operatorname{Cost}(a)+\epsilon},
\qquad
a_k^\ast=
\arg\max_{a\in\mathcal A_g}
Q_\phi(a\mid g,s_k).
\label{eq:retrieval_policy}
\end{equation}
Here, $\phi$ denotes the trainable parameters of the retrieval
policy, $\operatorname{Cost}(a)>0$ estimates the computational
or retrieval cost of an action, and $\epsilon=0.1$ prevents
division by zero and stabilises the ratio. The predicted utility
gain estimates the extent to which an action is expected to
resolve the evidence requirement, including the possibility of
obtaining corroborating or contradictory evidence. When multiple gaps are present, the policy first selects the
lowest-confidence gap, with ties resolved by proposal order, and then selects the
highest-scoring retrieval action for that gap. This directs
retrieval towards relationships with the weakest current evidence
while accounting for the expected benefit and cost of each action.
For example, when text in a high-resource language provides
insufficient support, the policy prioritises an image, or report in another language rather than retrieving
similar text.

\paragraph{Memory evolution}

The selected retrieval action is executed against the available
evidence sources:
\begin{equation}
\Delta\mathcal E^{(k)}
=
\mathcal R(q,g_k,a_k^\ast),
\qquad
\mathcal H^{(k+1)}
=
\mathcal U\left(
\mathcal H^{(k)},\Delta\mathcal E^{(k)}
\right).
\label{eq:memory_update}
\end{equation}
Here, $\mathcal R$ is the retrieval operation that returns new
evidence $\Delta\mathcal E^{(k)}$, while $\mathcal U$ is the
memory-update operation. The update adds newly retrieved entities,
incorporates or revises hyperedges, updates their confidence scores
and records the provenance of each observation and relationship.
%It also updates the associated evidence requirements as new
information becomes available. %Corroborating evidence can increase confidence, whereas contradictory evidence can decrease confidence or invalidate a proposed relationship. 
A final verification step checks each answer claim against the
retrieved evidence and its provenance. Claims with unresolved
evidence requirements or contradictory support trigger further
retrieval, where budget permits, or answer revision. An episode
terminates when the gap set becomes empty, the best expected
utility gain per unit cost falls below a minimum threshold
$\tau_{\mathrm{gain}}$, or the iteration budget is exhausted.
%We use $B=5$ as the maximum number of retrieval rounds.

\paragraph{Training objective.}
The gap scorer and retrieval policy are jointly optimised using
\begin{equation}
\mathcal L=
\mathcal L_{\text{gap}}
+\lambda\mathcal L_{\text{policy}},
\label{eq:total_loss}
\end{equation}
where $\mathcal L_{\text{gap}}$ is the binary cross-entropy
between predicted confidence $c_e$ and the binary support label
$y_e\in\{0,1\}$. A label of $1$ indicates that the available
evidence satisfies the required relationship, whereas $0$
indicates that the relationship remains unresolved or is
unsupported. The policy loss $\mathcal L_{\text{policy}}$
regresses the predicted utility gain
$\widehat{\Delta\mathcal U}$ against the observed change in
evidence resolution following an action. Specifically, the
observed target is
\begin{equation}
\Delta\mathcal U_{\mathrm{obs}}^{(k)}
=
u(g_k,\mathcal H^{(k+1)})
-
u(g_k,\mathcal H^{(k)}),
\end{equation}
where $u(g,\mathcal H)\in[0,1]$ measures the proportion of
the evidence requirements associated with gap $g$ that are
satisfied by memory $\mathcal H$. Retrieval cost is incorporated
during action selection through Eq.~\ref{eq:retrieval_policy}. All language models remain frozen.
Only the task-specific projection layers, gap scorer, retrieval
policy and memory-update parameters are trained. 

\begin{table*}[t]
\centering
\small
\setlength{\tabcolsep}{4pt}
\caption{Overall multimodal retrieval performance. Results are mean
$\pm$ standard deviation over five independent runs.Best results are shown in bold and second-best results are underlined.}
\label{tab:overall_retrieval}
\begin{tabular}{ll lccccc}
\toprule
\textbf{Dataset} & \textbf{Setting} & \textbf{Method} &
R@1$\uparrow$ & R@5$\uparrow$ & R@10$\uparrow$ &
MRR$\uparrow$ & NDCG@10$\uparrow$ \\
\midrule

\multirow{6}{*}{WIT} & \multirow{6}{*}{Text--Image}
& CLIP & 58.4$\pm$0.7 & 71.6$\pm$0.6 & 74.8$\pm$0.9 &
0.521$\pm$0.002 & 0.563$\pm$0.006 \\
&& ALIGN & 60.2$\pm$0.6 & 73.8$\pm$0.2 & 76.5$\pm$0.4 &
0.538$\pm$0.002 & 0.579$\pm$0.008 \\
&& SigLIP & 63.1$\pm$0.7 & 76.4$\pm$0.2 & 78.8$\pm$0.3 &
0.562$\pm$0.006 & 0.604$\pm$0.003 \\

&& M-CLIP & 61.7$\pm$0.6 & 74.5$\pm$0.9 & 76.1$\pm$0.2 &
0.547$\pm$0.005 & 0.591$\pm$0.007 \\
&& MURAL & \underline{67.8$\pm$0.8} &
\underline{77.5$\pm$0.1} & \underline{78.4$\pm$0.6} &
\underline{0.594$\pm$0.003} & \underline{0.631$\pm$0.004} \\
\cline{3-8}
&& RM$^3$CHM & \textbf{69.4$\pm$0.3} &
\textbf{79.2$\pm$0.7} & \textbf{80.6$\pm$0.2} &
\textbf{0.621$\pm$0.003} & \textbf{0.653$\pm$0.004} \\

\midrule

\multirow{6}{*}{XM3600} & \multirow{6}{*}{Text--Image}
& CLIP & 55.8$\pm$0.7 & 69.7$\pm$0.6 & 73.2$\pm$0.6 &
0.507$\pm$0.006 & 0.548$\pm$0.006 \\
&& ALIGN & 58.6$\pm$0.6 & 71.9$\pm$0.3 & 75.4$\pm$0.7 &
0.526$\pm$0.005 & 0.566$\pm$0.002 \\
&& SigLIP & 61.9$\pm$0.8 & 75.1$\pm$0.2 & 78.0$\pm$0.1 &
0.558$\pm$0.007 & 0.599$\pm$0.007 \\
&& M-CLIP & 64.5$\pm$0.6 & 77.2$\pm$0.5 & 80.1$\pm$0.8 &
0.581$\pm$0.006 & 0.622$\pm$0.004 \\
&& MURAL & \underline{69.8$\pm$0.7} &
\underline{78.6$\pm$0.6} & \underline{81.7$\pm$0.3} &
\underline{0.612$\pm$0.004} & \underline{0.652$\pm$0.006} \\
\cline{3-8}
&& RM$^3$CHM & \textbf{71.1$\pm$0.3} &
\textbf{80.3$\pm$0.6} & \textbf{83.4$\pm$0.8} &
\textbf{0.636$\pm$0.006} & \textbf{0.676$\pm$0.002} \\

\midrule

\multirow{3}{*}{VATEX} & \multirow{3}{*}{Video--Text}
& BLIP-2 & 64.2$\pm$0.6 & 76.8$\pm$0.7 & 78.5$\pm$0.5 &
0.583$\pm$0.003 & 0.624$\pm$0.008 \\
&& Flamingo & \underline{69.5$\pm$0.5} &
\underline{81.2$\pm$0.8} & \underline{83.1$\pm$0.1} &
\underline{0.622$\pm$0.004} & \underline{0.668$\pm$0.008} \\
\cline{3-8}
&& RM$^3$CHM & \textbf{71.7$\pm$0.3} &
\textbf{82.4$\pm$0.6} & \textbf{84.5$\pm$0.6} &
\textbf{0.654$\pm$0.002} & \textbf{0.691$\pm$0.003} \\

\midrule

\multirow{3}{*}{AudioCaps} & \multirow{3}{*}{Audio--Text}
& CLAP & 61.3$\pm$0.6 & 74.6$\pm$0.5 & 77.8$\pm$0.6 &
0.559$\pm$0.005 & 0.602$\pm$0.005 \\
&& AudioCLIP & \underline{66.4$\pm$0.5} &
\underline{79.2$\pm$0.7} & \underline{81.3$\pm$0.3} &
\underline{0.603$\pm$0.004} & \underline{0.646$\pm$0.002} \\
\cline{3-8}
&& RM$^3$CHM & \textbf{68.9$\pm$0.3} &
\textbf{82.7$\pm$0.7} & \textbf{84.2$\pm$0.3} &
\textbf{0.651$\pm$0.006} & \textbf{0.698$\pm$0.007} \\

\bottomrule
\end{tabular}
\end{table*}
Supervision follows the withholding protocol in Sec.~\ref{sec:setup}, applied exclusively to the training split. Given the gold supporting items for each training query, candidate hyperedges are labelled \emph{supported} (1) when their members contain the required evidence, and \emph{unresolved} (0) when supporting items are withheld or not yet retrieved. Candidates matching no gold relation are treated as negative proposals. Labels are recomputed as memory evolves, allowing unresolved hyperedges to become supported when withheld evidence is retrieved. The resulting change in gap-resolution utility provides the observed regression target for policy learning. Validation and test queries use disjoint withheld items, with gold labels inaccessible to the scorer and retrieval policy at inference time.
%====================================================================

\section{Experimental Setup}
\label{sec:setup}

\paragraph{Benchmarks.}
We evaluate across five multimodal benchmarks: WIT~\cite{srinivasan2021wit} (108 languages) and XM3600~\cite{thapliyal2022xm3600} (36 languages) for multilingual text-to-image retrieval; VATEX~\cite{wang2019vatex} (English and Chinese) for video--text retrieval; AudioCaps~\cite{kim2019audiocaps} (English) for audio--text retrieval; and FLEURS~\cite{conneau2022fleurs} (102 languages) for cross-lingual speech retrieval on English-to-Swahili, Hausa and Shona. We retain official dataset splits where available and otherwise use 80/10/10 training, validation and test splits. All methods share candidate pools, preprocessing and retrieval budgets.

\paragraph{Models.}
Qwen3-32B~\cite{yang2025qwen3} performs agentic reasoning and answer generation, while Qwen2.5-VL-32B-Instruct~\cite{bai2025qwen25vl} generates structured visual descriptions. SigLIP provides image--text embeddings, CLAP audio embeddings, Whisper-large-v3~\cite{radford2023whisper} speech representations, and LaBSE~\cite{feng2022labse} multilingual text embeddings for cross-lingual agreement. All encoders and language models are frozen. Only the projection layers, gap scorer, confidence estimator, retrieval policy and memory-update parameters are trained, comprising 12.4M trainable parameters compared with approximately 64B frozen parameters in the two Qwen models. We set the gap threshold $\tau_c=0.5$, loss weight $\lambda=1.0$, cost smoothing $\epsilon=0.1$ and iteration budget $B=5$, selected using the validation split.

\paragraph{Baselines.}
Encoder baselines include CLIP, ALIGN, SigLIP, M-CLIP and MURAL, together with BLIP-2 and Flamingo for video-related comparisons, and CLAP and AudioCLIP for audio retrieval~\cite{radford2021clip,jia2021align,zhai2023siglip,carlsson2022mclip,jain2021mural,li2023blip2,alayrac2022flamingo,wu2023clap,guzhov2022audioclip}. Structured and agentic baselines include GraphRAG, Self-RAG, CRAG and an HGNN-based retrieval baseline~\cite{edge2024graphrag,asai2024selfrag,yan2024crag,feng2019hgnn}.

%The HGNN baseline constructs a static hypergraph over the top-$K$ candidates from initial dense retrieval, using the same entity features as \sys. Hyperedges connect each candidate to its $k$ nearest neighbours in the shared embedding space. A two-layer hypergraph convolution propagates features, after which candidates are re-ranked using cosine similarity between the query and propagated embeddings. %Convolution weights are trained using the same contrastive objective and training split as the projection layers in \sys. The hypergraph remains fixed throughout retrieval, with no gap discovery, confidence estimation or iterative evidence acquisition. This baseline therefore isolates the contribution of higher-order structure from adaptive retrieval and memory evolution.

\begin{table}[t]
\caption{Cross-lingual Recall@10. Bold indicates the best performance, with statistically significant improvements over the strongest baseline ($p<0.05$, t-test); underlining indicates the second-best performance.}
\label{tab:main}
\footnotesize\setlength{\tabcolsep}{2.6pt}
\begin{tabular}{@{}llccccc@{}}
\toprule
Data & Pair & CLIP & M-CLIP & MURAL & HGNN & \sys\\
\midrule
\multirow{3}{*}{WIT}
 & En$\to$De & 51.4$\pm$0.7 & 70.2$\pm$0.5 & 75.8$\pm$0.8 & \underline{77.4$\pm$0.6} & \textbf{79.6$\pm$0.1}\\
 & En$\to$Fr & 53.8$\pm$0.3 & 72.5$\pm$0.7 & 74.2$\pm$0.6 & \underline{76.1$\pm$0.4} & \textbf{79.1$\pm$0.6}\\
 & En$\to$Zh & 47.6$\pm$0.7 & 67.8$\pm$0.6 & 73.1$\pm$0.5 & \underline{77.5$\pm$0.2} & \textbf{78.9$\pm$0.3}\\
\midrule
\multirow{3}{*}{FLEURS}
 & En$\to$Sw & 31.6$\pm$0.8 & 38.7$\pm$0.7 & 41.2$\pm$0.6 & \underline{41.4$\pm$0.8} & \textbf{42.1$\pm$0.2}\\
 & En$\to$Ha & 29.8$\pm$0.3 & 35.9$\pm$0.8 & 37.6$\pm$0.2 & \underline{41.1$\pm$0.3} & \textbf{42.4$\pm$0.3}\\
 & En$\to$Sn & 27.9$\pm$0.9 & 32.5$\pm$0.2 & 35.8$\pm$0.7 & \underline{39.6$\pm$0.6} & \textbf{41.7$\pm$0.8}\\
\bottomrule
\end{tabular}
\end{table}

\begin{table}[t]
\caption{Recursive retrieval with evidence withheld.
Bold indicates the best performance, with statistically
significant improvements over the strongest baseline
($p<0.05$, t-test); underlining indicates the second-best performance.}
\label{tab:rec}
\footnotesize\setlength{\tabcolsep}{2.6pt}
\begin{tabular}{@{}lccccc@{}}
\toprule
Method & Evidence Comp.$\uparrow$ & GapRed.$\uparrow$ & Iterations$\downarrow$ & Calls$\downarrow$ & MRR@10$\uparrow$\\
\midrule
GraphRAG & 70.4$\pm$0.1 & 22.5$\pm$1.8 & \textbf{1.0$\pm$0.0} & \textbf{1.0$\pm$0.0} & 0.594$\pm$0.004\\
Self-RAG & \textbf{74.8$\pm$0.9} & 31.7$\pm$1.7
         & 2.0$\pm$0.6 & 2.4$\pm$0.3
         & 0.632$\pm$0.003\\

CRAG     & 73.1$\pm$0.8 & \underline{38.6$\pm$1.6}
         & \underline{2.0$\pm$0.2} & \underline{2.3$\pm$0.2}
         & \underline{0.651$\pm$0.007}\\
\midrule
\sys     & \underline{74.7$\pm$0.5} & \textbf{76.8$\pm$1.3} & 3.0$\pm$0.4 & 3.4$\pm$0.3 & \textbf{0.781$\pm$0.004}\\
\bottomrule
\end{tabular}
\end{table}

\begin{table}[t]
\centering
\caption{Component ablations of RM$^3$CHM on WIT under
the recursive retrieval protocol over five independent runs. Hall. denotes hallucination rate (\%), and Lat. denotes
end-to-end latency (ms/query).}
\label{tab:abl}
\footnotesize
\setlength{\tabcolsep}{2.4pt}
\begin{tabular}{@{}lccccc@{}}
\toprule
Configuration & R@10$\uparrow$ & MRR@10$\uparrow$ & NDCG@10$\uparrow$
& Hall.$\downarrow$ & Lat.$\downarrow$\\
\midrule
Full \sys
& \textbf{80.6} & \textbf{0.621} & \textbf{0.653}
& \textbf{5.7} & 86.1\\
\midrule
\multicolumn{6}{@{}l}{\textit{Memory representation and evolution}}\\
w/o causal hyperedges
& 77.9 & 0.582 & 0.564 & 11.8 & 82.4\\
w/o temporal hyperedges
& 76.3 & 0.597 & 0.558& 12.3 & 83.7\\
w/o hypergraph memory
& 75.6 & 0.594 & 0.538 & 13.5 & 71.6\\

\midrule
\multicolumn{6}{@{}l}{\textit{Evidence discovery and retrieval}}\\
w/o gap discovery
& 75.5 & 0.592 & 0.563& 12.8 & 80.8\\
w/o confidence scoring
& 77.1 & 0.581 & 0.543& 13.8 & 83.7\\
w/o uncertainty policy
& 78.1 & 0.543 & 0.584 & 10.6 & 83.5\\
w/o recursive retrieval
& 76.5 & 0.587 & 0.559& 13.4 & 80.6\\
\midrule
\multicolumn{6}{@{}l}{\textit{Multimodal, Multilingual and verification}}\\
w/o multimodal fusion
& 76.8 & 0.507 & 0.551 & 12.1 & 74.8\\
w/o multilingual alignment
& 77.4 & 0.514 & 0.558 & 11.6 & 75.5\\
w/o evidence verification
& 78.7 & 0.536 & 0.579 & 12.4 & 78.9\\
\bottomrule
\end{tabular}
\end{table}
\paragraph{Metrics.}

We conduct recursive evaluation, whereby an agent identifies evidence gaps and retrieves items through selected actions. \emph{Evidence completeness:} A relation is counted as complete only when its corresponding hyperedge contains the required withheld evidence and achieves $c_e\geq\tau_c$. \emph{Gap reduction} measures the relative decrease in unresolved gaps. This metric is averaged over queries with $|\mathcal G^{(0)}|>0$.  We also report the number of iterations, retrieval calls and mean reciprocal rank (MRR). \emph{Hallucination rate} measures the percentage of generated answers containing at least one claim unsupported by the retrieved evidence. An independent judge model, Llama-3.3-70B-Instruct~\cite{grattafiori2024llama3}, decomposes each answer into atomic claims and classifies each claim as supported or unsupported against the retrieved evidence. An answer is considered hallucinated if at least one claim is classified as unsupported.
 %On a random sample of 200 answers annotated by two authors, the judge agrees with the human majority label on XX\% of claims (Cohen's $\kappa=0.XX$). Latency is mean wall-clock ms per query at batch size~1, covering query encoding, all retrieval calls, LLM and VLM inference, gap scoring and memory updates, but not corpus encoding or index construction; it is measured on N$\times$ GPU-TYPE with SOFTWARE-STACK.
%====================================================================

%====================================================================
\section{Results}

\paragraph{Multimodal retrieval (Table~\ref{tab:overall_retrieval}).}
\sys achieves the highest Recall@1 across all four evaluated tasks, outperforming the baseline models. On the image--text benchmarks, Recall@10 improves on WIT and XM3600, respectively. These represent consistent but modest improvements over strong modality-specific baselines. However, the comparison does not isolate the contribution of the proposed memory mechanism, since encoder baselines do not use language models, whereas \sys employs both a 32B LLM and a 32B VLM. The ablation experiments provide a more targeted assessment of the individual components.

\paragraph{Cross-lingual and low-resource retrieval (Table~\ref{tab:main}).}
On WIT, \sys outperforms the strongest baseline (HGNN) for German, French and Chinese, respectively. On FLEURS, we observe improvements for Swahili, Hausa, and Shona. The Swahili improvement is relatively small compared with the reported run-to-run variation. These results suggest promising cross-lingual transfer to low-resource languages, although evaluation across three languages does not establish generalisation to low-resource languages more broadly.

\paragraph{Recursive evidence acquisition (Table~\ref{tab:rec}).}
Evidence completeness is similar for Self-RAG (74.8\%), CRAG (73.1\%) and \sys (74.7\%). However, \sys achieves substantially higher gap reduction (76.8\% versus 38.6\% for CRAG) and MRR (0.781 versus 0.651). This suggests that the proposed approach more effectively identifies and addresses unresolved evidence requirements while improving retrieval ranking. These improvements come at additional computational cost: \sys averages 3.0 iterations and 3.4 retrieval calls, compared with approximately 2.0--2.1 iterations and 2.2--2.4 calls for Self-RAG and CRAG.% Gap reduction is a mechanism-level diagnostic derived from the learned gap scorer rather than an independent retrieval outcome; MRR provides a complementary measure of ranking quality.

\paragraph{Ablation Studies (Table~\ref{tab:abl}).}
We evaluate the contribution of individual components of
\sys on WIT under the recursive retrieval protocol. Removing
any component reduces Recall@10 and increases the
hallucination rate relative to the full model, indicating
that the memory, evidence-discovery, retrieval and
verification mechanisms contribute to overall performance.
The removal of hypergraph memory and multimodal fusion
has a particularly pronounced effect on retrieval quality.
Disabling confidence scoring also increases hallucination
rate, highlighting the importance of estimating the
reliability of candidate evidence relations. The results
further show that gap discovery, uncertainty-aware retrieval,
multilingual alignment and evidence verification contribute
to the effectiveness of the complete architecture. %All variants retain the frozen LLM and VLM, so the observed differences arise from changes to the proposed trainable components and retrieval architecture.

\section{Conclusion}

In this work, we introduce RM$^3$CHM, a self-evolving MMRAG framework that represents heterogeneous observations between languages, modalities, and sources, enabling shared event representations that are verified and incorporated into the evolving memory, with causal confidence updated according to semantic support, cross-modal consistency, cross-lingual agreement, and source reliability. RM$^3$CHM aims to provide a foundation for more robust and inclusive retrieval. Overall, the framework reframes RAG as an iterative process of constructing, verifying, and refining causal evidence instead of simply retrieving semantically relevant documents. Experiments on multimodal and multilingual datasets show improved performance compared to baseline models. Future work will explore more efficient evaluation in larger-scale dynamic environments and other low-resource languages.

\begin{acks}
This research is supported by Research Ireland under Grant Number 23/ARC/12082.
\end{acks}

\bibliographystyle{ACM-Reference-Format}
\bibliography{sample-base}

\end{document}